%% file: main.tex
\documentclass[conference,compsoc]{IEEEtran} 
\usepackage{xspace}
\usepackage{graphicx}
\usepackage{xcolor}
\usepackage{cleveref}
\usepackage{algorithm}
\usepackage{algorithmic}
\usepackage{multirow}
\usepackage{caption}
\usepackage{subcaption}
\usepackage{amssymb}
\usepackage{pifont}
\newcommand{\cmark}{\textcolor{green!60!black}{\ding{51}}}
\newcommand{\xmark}{\textcolor{red}{\ding{55}}}
\usepackage{booktabs}
\providecommand{\algorithmicinput}{\textbf{input}}
\providecommand{\algorithmicoutput}{\textbf{output}}
\providecommand{\INPUT}{\item[\algorithmicinput]}
\providecommand{\OUTPUT}{\item[\algorithmicoutput]}
\usepackage{dsfont}
\usepackage{stmaryrd}

\ifCLASSOPTIONcompsoc
  \usepackage[nocompress]{cite}
\else
  \usepackage{cite}
\fi
\ifCLASSINFOpdf
\else
\fi
\usepackage{url}

\begin{document}
\input{macros}

%
\title{How blind is blind review? Evaluating 
techniques for deanonymizing reviews}

\author{\IEEEauthorblockN{Anna Gerchanovsky}
\IEEEauthorblockA{Duke University}
\and
\IEEEauthorblockN{Michael K. Reiter}
\IEEEauthorblockA{Duke University}
}


%


\maketitle

\begin{abstract}
  In this work, we perform authorship
  attribution on a dataset of paper reviews to reveal reviewer
  identities. We use a combination of analyzing citations in the
  review, review embeddings, and LLM queries in order to identify the
  true reviewer from a list of over 9,000 candidate reviewers in the
  NLP space.  We are able to correctly identify the reviewer for up to
  19.76\% of reviews.  
  Most steps of our method are entirely style-agnostic, 
  instead revealing reviewer identities through the semantic 
  content of their reviews and citations.
  In particular, citations in the review are
  highly effective at revealing reviewer identity.
  We explore mitigations and find that, when present, the removal 
  of citations can greatly reduce the risk of deanonymization.
\end{abstract}


%
\IEEEpeerreviewmaketitle

\input{intro}
\input{related}
\input{methods}
\input{ranking}
\input{attribution}
\input{mitigations}
\input{discussion}
\input{conclusion}



%
\bibliographystyle{IEEEtran}
\bibliography{full,refs}

\end{document}

%% file: macros.tex
\newif\ifdraft
\drafttrue
\draftfalse

\newcommand{\SysName}{ReviewPaperName\xspace}
\newcommand{\sysName}{ReviewPaperName\xspace}

\NewDocumentCommand{\placeholderNumber}{}{\textcolor{orange}{\ensuremath{X}\xspace}}

\NewDocumentCommand{\selfCiteScore}{}{\ensuremath{\mathit{self\_cite}}\xspace}
\NewDocumentCommand{\citeOverlapScore}{}{\ensuremath{\mathit{overlap}}\xspace}
\NewDocumentCommand{\coAuthorScore}{}{\ensuremath{\mathit{coauthor}}\xspace}
\NewDocumentCommand{\twoHopScore}{}{\ensuremath{\mathit{two\_hop}}\xspace}
\NewDocumentCommand{\score}{}{\ensuremath{\mathit{cascade}}\xspace}
\NewDocumentCommand{\review}{}{\ensuremath{r}\xspace}
\NewDocumentCommand{\reviewReferences}{}{\ensuremath{P_\mathit{rev}}\xspace}
\NewDocumentCommand{\paper}{}{\ensuremath{p}\xspace}
\NewDocumentCommand{\paperOne}{}{\ensuremath{p'}\xspace}
\NewDocumentCommand{\paperTwo}{}{\ensuremath{p''}\xspace}
\NewDocumentCommand{\weightFunc}{o o}{\ensuremath{\mathit{weigh}\IfNoValueF{#1}{\mathopen{(}{#1}\IfNoValueF{#2}{,\,{#2}}\mathclose{)}}}\xspace}
\NewDocumentCommand{\weightVal}{}{\ensuremath{w}\xspace}
\NewDocumentCommand{\weightMethod}{}{\ensuremath{m}\xspace}
\NewDocumentCommand{\weightMethodYear}{}{\ensuremath{m_\mathit{year}}\xspace}
\NewDocumentCommand{\cutoffYear}{}{\ensuremath{2023}\xspace}
\NewDocumentCommand{\weightMethodCite}{}{\ensuremath{m_\mathit{cite}}\xspace}
\NewDocumentCommand{\yearPublished}{}{\ensuremath{.\mathit{year}}\xspace}
\NewDocumentCommand{\authors}{}{\ensuremath{.\mathit{authors}}\xspace}
\NewDocumentCommand{\citations}{}{\ensuremath{.\mathit{citations}}\xspace}
\NewDocumentCommand{\references}{}{\ensuremath{.\mathit{references}}\xspace}
\NewDocumentCommand{\candidateReviewer}{}{\ensuremath{x}\xspace}
\NewDocumentCommand{\coAuthors}{}{\ensuremath{Y}\xspace}
\NewDocumentCommand{\coAuthor}{}{\ensuremath{y}\xspace}
\NewDocumentCommand{\papersAuthored}{}{\ensuremath{.\mathit{papers}}\xspace}
\NewDocumentCommand{\reviewerPapers}{}{\ensuremath{P_\mathit{x}}\xspace}
\NewDocumentCommand{\cossim}{o o}{\ensuremath{\mathit{cosine\_sim}\IfNoValueF{#1}{\mathopen{(}{#1}\IfNoValueF{#2}{,\,{#2}}\mathclose{)}}}\xspace}

%% file: intro.tex
\section{Introduction}
\label{sec:intro}
Peer review today faces a variety of
challenges~\cite{Shah:2022:Overview}, including collusion
rings~\cite{Littman:2021:Rings}, identity
theft~\cite{Shah:2025:Theft}, and AI-written
reviews~\cite{Kamath:2026:ICML}.  While AI can aid in mitigating some
challenges in peer review---for example, plagiarism
detection~\cite{Sarker:2024:Democratizing}---AI also poses a wide
range of new threats.  Several methods have been studied to
deanonymize \textit{paper} authors, using other published
manuscripts~\cite{Bharadhwaj:2020:Arxiv}, the paper's
citations~\cite{Hill:2003:Myth}, semantic and stylistic
embeddings~\cite{Bauersfeld:2023:Deep, Rahgouy:2025:Combined} and,
notably, LLMs~\cite{Gloire:2026:Threaten}.  In comparison, the
deanonymization of \emph{review} authors has been studied in only a
few works~\cite{Nanavati:2011:HerbertWest, Zhang:2025:Tournament}.

In this paper, we present the first study, to our knowledge, of
reviewer deanonymization where the attacker needs no insider knowledge,
such as access to unblinded reviews from past years acquired by previously 
serving as a member of the program committee,
\emph{and} directly reveals reviewer identities, rather than matching
reviews to text written by the same anonymous reviewer.  Our work finds that,
with only access to publicly available lists of past reviewers from
ACL Rolling Review and their previously published papers, 
an attacker can narrow down the possible reviewers
from over 9,000 to 1,000 containing the correct reviewer for 50\% of
reviews, to 500 for 40\% of reviews, to just 5 for 24.19\% of reviews,
and find the correct individual reviewer for 19.76\% of reviews.
This attack works by first ranking candidates using their authored
papers and citation behavior.  We find multiple methods that perform
comparably well in ranking the author of a review in the top 500
candidates.  Then, given a review and 500 candidates that include the
true reviewer, an LLM can correctly identify the true reviewer for up
to 68.42\% of reviews.

While maintaining reviewer anonymity is a standard in 
computer science~\cite{ACL:Guides, IEEE:ReviewGuide}, 
guidelines regarding review composition can be inconsistent,
in ways that we find matter for reviewer anonymity.
ACL Rolling Review recommends citing specific articles 
in reviews: ``\xmark Instead of: 
The paper is missing relevant references,
\cmark Use: The paper is missing references 
XYZ''~\cite{ACL:Guides}.
On the other hand, IEEE recommends reviewers reference areas 
of research over specific articles: ``...we encourage you to recommend 
particular topic areas, rather than specific articles''~\cite{IEEE:ReviewGuide},
though this guidance seems to be primarily motivated by preventing 
irrelevant, unnecessary, or self-serving references.
In our work, we find that the latter is better guidance when it comes to 
maintaining anonymity: while the reviewer identity was predicted 
in up to 28.26\% of reviews that include citations to individual articles,
this is the case for no more than 14.74\% of citation-less reviews.
This is partially driven by some reviewers citing themselves.
When a reviewer cites themselves in a review, the accuracy is even 
higher---over 57\% across methods and up to 100\% with some methods.
However, reviews that include citations but do not cite themselves
are still deanonymized more often than reviews that include no citations.

Most steps in our deanonymization method are style-agnostic. We use
citations, which are unaffected by style, and semantic embeddings.  In
contrast, our experiments with stylistic embeddings showed they were
significantly less effective.  
We found that the paraphrasing of reviews, while somewhat 
useful as a mitigation against our attack, was significantly
less effective than the removal of citations from a review.
As such, there appears to be a tension between reviewer
  anonymity and review specificity, at least in cases where references 
  to specific papers in a review are relevant and necessary.

Our paper is organized as follows:
We begin by covering related work in \cref{sec:related}.
We then describe our data collection, including the dataset of 
reviews and reviewers used in our work, in \cref{sec:methods}.
We then cover our methods and results for ranking reviewers 
in \cref{sec:ranking} and authorship attribution with an LLM  
in \cref{sec:attribution}.
We introduce some mitigations to prevent the deanonymization of 
reviewers in \cref{sec:mitigations} and discuss why this attack 
works, alternative applications of this attack, 
and ethical considerations in \cref{sec:discussion}.
We conclude in \cref{sec:conclusion}.

%% file: related.tex
\section{Related Work}
\label{sec:related}
In this section, we cover related work.
We begin by covering peer review broadly in~\cref{sec:related:peer}, as well
as how AI and peer review intersect in~\cref{sec:related:peer:ai} and 
issues that peer review faces in~\cref{sec:related:peer:issues}.
Next, we cover work related to deanonymization and authorship 
attribution (\cref{sec:related:deanon}), including deanonymization in 
peer review (\cref{sec:related:deanon:peer}), different attack settings 
for authorship attribution (\cref{sec:related:deanon:setting}),
and methods for preventing authorship attribution 
and related attacks in \cref{sec:related:deanon:reanon}.

\subsection{Peer Review}
\label{sec:related:peer}
In \textit{single-blind} review, reviewers are aware of the identity
of the authors but authors are blind to the identity of the reviewers.
In \textit{double-blind} review, authors are hidden from reviewers, as
well.  There is evidence that single-blind review results in more bias
than double-blind review, because reviewers can be influenced by the
prestige of author institutions or author
gender~\cite{Snodgrass:2006:Blind}.  An orthogonal type of blindness,
where reviewers are blind to each other's identity, can provide some
benefits as well~\cite{Rastogi:2024:Trial}.  Reviewer anonymity from
authors is a tenet of all of these review methodologies, however.

\subsubsection{AI and Peer Review}
\label{sec:related:peer:ai}
AI has a wide range of potential uses in peer review.
In the study of peer review, datasets like PeerRead~\cite{Kang:2018:PeerRead}
and NLPeer~\cite{Dycke:2023:NLPeer} have been used in NLP tasks 
such as score prediction and acceptance classification, as well as
reviewer assistance through edit suggestions.
AI can help in reviewer assignment, in reviewing manuscripts,
and in writing the review itself~\cite{Kuznetsov:2024:WhatCan}.
Sarker et al.\ advocate for a human-led peer review process done in 
collaboration with AI, including the use of AI
for plagiarism detection~\cite{Sarker:2024:Democratizing}.
Hidden prompt injection in manuscript PDFs can be used to detect 
AI-written reviews~\cite{Rao:2025:Peer}:
this method was used in 2026 to desk-reject 497 papers by 
paper reviewers
who violated LLM usage policies at 
ICML~\cite{Kamath:2026:ICML}.

\subsubsection{Issues in Peer Review}
\label{sec:related:peer:issues}
While certain applications of AI benefit peer review,
it also poses unique issues. 
Large language models can reveal manuscript author identities,
threatening double-blind review~\cite{Gloire:2026:Threaten},
as we discuss further in \cref{sec:related:deanon:peer}.
Authors can craft papers in a way that inflates the scores
given in LLM-written reviews~\cite{Lin:2025:Break}.
PDF editing can circumvent AI-based plagiarism detection 
and game reviewer assignment---allowing authors 
to be assigned a reviewer of their choice~\cite{Tran:2019:Phantom}.

The ability of authors to influence which reviewers they are assigned
undermines double-blind review. 
In collusion rings, author-reviewers might positively bid on each other's 
papers, with the goal of being assigned as each other's reviewers and 
both leaving positive 
reviews~\cite{Littman:2021:Rings,LeytonBrown:2024:Matching}.
Mitigations of collusion rings often include developing matching
algorithms that prevent loops of reviewer 
assignment~\cite{Guo:2018:Kloop,Boehmer:2022:Hard},
preventing malicious assignment with 
randomization~\cite{Jecmen:2020:Randomized}, or
enforcing reviewer geographic diversity~\cite{Jecmen:2022:Tradeoffs}.
Research into the detection of bidding-based collusion has included
the creation of malicious bidding datasets~\cite{Jecmen:2023:Dataset}
and the evaluation of how possible detection is, depending on the
number of colluding reviewers and how likely they are to bid
on each other's papers~\cite{Jecmen:2025:Detecting}. 
However, this collusion is possible even without bidding:
to increase the probability of a manuscript being assigned to a 
specific reviewer, colluding authors can edit manuscript abstracts
and reviewers can curate their archive of 
past work~\cite{Hsieh:2025:Collusions}.
Additionally, all the same strategies used in collusion rings to game
reviewer assignment can be used by individual actors through identity 
theft~\cite{Shah:2025:Theft},
where an author's fake identity can be assigned to review his or her own paper.
Finally, a lone dishonest reviewer can increase the probability
of his or her own paper's acceptance by intentionally lowering the ratings
of other papers when reviewing~\cite{Shah:2022:Overview}.

\subsection{Authorship Attribution and Deanonymization}
\label{sec:related:deanon}

Our work is related to previous work on authorship attribution and 
deanonymization,
though it differs from most work in this field in that it aims to 
reveal the identity of paper reviewers.
Historically, deanonymization has often consisted of linking an
entry in an anonymous database to the individual it belongs to,
including movie rating history of Netflix 
accounts~\cite{Narayanan:2008:Netflix}, 
connections in social network graphs~\cite{Narayanan:2009:Network}, 
spatio-temporal data~\cite{DeMontjoye:2013:Crowd},
and demographic information in medical or voting 
records~\cite{Sweeney:2000:Simple}. 
These entries can be linked to real-world identities through 
cross-referencing with auxiliary, non-anonymous datasets,
such as medical data from voting data~\cite{Sweeney:2000:Simple},
social networks from other social networks~\cite{Narayanan:2009:Network},
and Netflix accounts from IMDB ratings~\cite{Narayanan:2008:Netflix}.

Stylometry---the authorship attribution of a piece or pieces of text 
through writing style---has 
been used to identify the authors of 
code~\cite{CaliskanIslam:2015:Code} and reveal the identity of 
online profiles, such as profiles on 
Reddit~\cite{Wegmann:2022:Style,Lermen:2026:Large}
or Hacker News~\cite{Lermen:2026:Large}, and has been proposed
to be used in social media forensics~\cite{Rocha:2016:Forensics}.
It can be used to link an anonymous blog to a public blog 
written by the same author~\cite{Narayanan:2013:Blog}.
This can be done through training embedding models that recognize 
style~\cite{Wegmann:2022:Style}, through using a combination
of embeddings and LLMs~\cite{Lermen:2026:Large},
and through direct prompting of 
LLMs~\cite{Huang:2024:Authorship,Zhang:2026:Risks}.
A benefit of direct LLM prompting is that the resulting authorship
attribution decisions can be explainable in natural 
language~\cite{Huang:2024:Authorship}.
On AIDBench, a dataset for authorship identification that includes
arXiv papers, the Enron email dataset, the blog authorship 
corpus~\cite{Schler:2006:Blog},
the IMDB62 dataset~\cite{Seroussi:2010:IMDB62}, 
and the Guardian corpus dataset~\cite{Stamatatos:2013:Guardian},
LLMs are successful at identifying which pieces of text share an 
author at an above-random chance~\cite{Wen:2024:AIDBench}.

\subsubsection{Deanonymization in Peer Review}
\label{sec:related:deanon:peer}

Authorship attribution of paper authors threatens peer review---for papers
that are publicly available on arXiv prior to peer review, 
a high reputation on arXiv is positively correlated with paper 
acceptance~\cite{Bharadhwaj:2020:Arxiv}.
A combination of semantic and stylistic embeddings can be used
to correctly identify a paper author out of a set of 100 potential 
authors over 70\% of the time~\cite{Rahgouy:2025:Combined}.
A combination of citation and content embeddings can result in 
authorship attribution accuracy of over 90\% on prolific 
paper authors~\cite{Bauersfeld:2023:Deep}.
Given just the title and abstract, LLMs greatly outperform 
human evaluators in identifying a true author from a set of 
five, achieving ``efficient anonymity collapse''~\cite{Gloire:2026:Threaten}.
However, without an LLM, paper citations alone (particularly self-citations) 
can achieve significant authorship attribution accuracy~\cite{Hill:2003:Myth}.

Authorship identification of paper authors is, in general, easier to evaluate
through publicly available paper datasets with known authors 
than authorship identification of paper reviewers.
A combination of embedding, citation, and LLM based methods has been 
used for identifying the authors of papers, and embeddings and 
LLMs have both been used in identifying the authors of reviews.
The applications differ in that citations are generally more sparse 
for reviews and that a ground truth---how someone writes reviews---is 
not generally available.
Rather than matching reviews to authors, Zhang et al.\ match
reviews provided by user study participants 
to reviews written by the same author with participant confirmation
using a combination of embeddings and LLM queries~\cite{Zhang:2025:Tournament}.
Similarly, Wang et al.\ match post-publication reviews to submissions 
(paper and rebuttal) 
written by reviewers~\cite{Wang:2026:ECHO}.
Nanavati et al.\ use faux reviews collected in a classroom setting as well 
as real reviews collected through requests to PC members 
to train a classifier for reviewer identification,
under the assumption that the attacker is a PC member with non-blind
access to past reviews~\cite{Nanavati:2011:HerbertWest}.
To our knowledge, our work is the first to 
perform direct review-to-author attribution using a large set of candidate
reviewer identities, voluntarily provided by reviewers~\cite{Dycke:2022:Yes},
in the NLPeer dataset~\cite{Dycke:2023:NLPeer}.
Our work is also the first to directly use citation-based methods 
for review deanonymization.

\subsubsection{Attack Settings}
\label{sec:related:deanon:setting}
We compare related work based on setting in \cref{tab:related:settings}.
Authorship attribution problems can differ on a few axes.
The first of these is what the input type and match type are. 
In one setting, an input text is matched to another text 
written by the same author~\cite{Wegmann:2022:Style,Wen:2024:AIDBench,
Zhang:2025:Tournament}.
A variant of this may be matching a piece of text to 
tuples of candidate authors and a piece of text written by 
each or vice versa~\cite{Huang:2024:Authorship,Zhang:2026:Risks}.
In other cases, a piece of text is matched to an author 
directly~\cite{Hill:2003:Myth,Nanavati:2011:HerbertWest,CaliskanIslam:2015:Code,
Bauersfeld:2023:Deep,Rahgouy:2025:Combined,Gloire:2026:Threaten}.
Our work falls into the latter category.
When the match is made to a piece of text with a publicly known author,
the two settings are close to equivalent in outcome and differ 
mostly in implementation.
However, when evaluating reviews, the outcome differs 
in these two settings: matching a review to another review
does not reveal author identity. 
Another variant is matching anonymous profiles (with associated text)
to real-world identities~\cite{Narayanan:2008:Netflix,Lermen:2026:Large,
Narayanan:2013:Blog}.

The other axis on which authorship attribution work differs 
is the number of candidate matches (text or author) and how 
they are determined.
In a closely related area to authorship attribution, authorship verification
is concerned with verifying whether a match---either a piece of text 
and an identity or two pieces of text---is 
correct~\cite{CaliskanIslam:2015:Code,Wegmann:2022:Style,Wen:2024:AIDBench}.
In authorship attribution,
the goal can be to find a correct 
match from a varying number of candidates.
In some cases, there are only two candidates~\cite{CaliskanIslam:2015:Code,
Wegmann:2022:Style}.
The number of candidates can range from up to 
100~\cite{Nanavati:2011:HerbertWest,CaliskanIslam:2015:Code,
Bauersfeld:2023:Deep,Huang:2024:Authorship,Wen:2024:AIDBench,
Rahgouy:2025:Combined},
to hundreds~\cite{CaliskanIslam:2015:Code,Bauersfeld:2023:Deep}
or thousands~\cite{Hill:2003:Myth,CaliskanIslam:2015:Code,Bauersfeld:2023:Deep,
Zhang:2025:Tournament,Lermen:2026:Large}.
In some cases, when the candidate pool is large, this approximates 
finding a match from \emph{all potential real-world candidates}:
Lermen et al.~\cite{Lermen:2026:Large} collect 89,000 Hacker News profiles,
Hill et al.~\cite{Hill:2003:Myth} collect 7,424 authors from the KDD Cup 2003
paper archive, and Zhang et al.~\cite{Zhang:2025:Tournament} collect 
almost 150,000 reviews from OpenReview. 
When the list of candidates is large, methods often include
first narrowing down the list of potential candidates 
before performing authorship attribution~\cite{Zhang:2025:Tournament,
Lermen:2026:Large,Zhang:2026:Risks}.
Our work falls into the last two categories:
we collect a list of over 9,000 reviewers who have ever reviewed at 
our venues of interest and we employ various methods to narrow 
the list of candidates down to 500.

\begin{table}[h]
    \centering
    \caption{
        Attack settings for related work in authorship attribution.
        Some papers include experiments on multiple settings; 
        we include the setting which is most related to ours.
        When embeddings are used, unless they are specified to be 
        stylistic, they are considered semantic.
        We consider vectors of stylistic features to be 
        stylistic embeddings.
        We note when LLMs were prompted to focus 
        on stylistic features.
        We do not distinguish between papers and paper abstracts.
    }
    \label{tab:related:settings}
    \begin{tabular}{@{}r@{\hspace{1em}}r@{\hspace{1em}}r@{\hspace{1em}}r@{\hspace{1em}}r@{\hspace{0.5em}}r@{\hspace{0.5em}}r@{\hspace{0.5em}}r@{\hspace{0.5em}}r@{\hspace{0.5em}}r@{}}
    \toprule
        ref & input & match type & \# cands 
            & \rotatebox{90}{stylistic emb} 
            & \rotatebox{90}{semantic emb} 
            & \rotatebox{90}{citations}
            & \rotatebox{90}{other features}
            & \rotatebox{90}{LLM} 
            & \rotatebox{90}{LLM + style} \\
    \midrule
        \cite{Narayanan:2013:Blog} & post & blog or post & 100k & $\checkmark$ &  &  &  &  &  \\
        \cite{Wegmann:2022:Style} &  post &  post & 2 & $\checkmark$ &  &  &  &  &  \\
        \cite{CaliskanIslam:2015:Code} & code & programmer & 2--1600 & $\checkmark$ &  &  &  &  &  \\
        \cite{Lermen:2026:Large} & profile & identity & 1k--89k &  & $\checkmark$ &  &  & $\checkmark$ & $\checkmark$ \\
        \cite{Zhang:2026:Risks} & article & author + articles & 1000 &  &  &  & $\checkmark$ & $\checkmark$ & $\checkmark$ \\
        \cite{Huang:2024:Authorship} & text & author + texts & 10, 20 &  &  &  &  &  & $\checkmark$ \\
        \cite{Wen:2024:AIDBench} & paper & 10 papers & 20--100 &  & $\checkmark$ &  &  & $\checkmark$ &  \\
        \cite{Hill:2003:Myth} & paper & author & 7k &  &  & $\checkmark$ &  &  &  \\
        \cite{Rahgouy:2025:Combined} & paper & author & 100 & $\checkmark$ & $\checkmark$ &  &  &  & \\
        \cite{Gloire:2026:Threaten} & paper & author & 5 &  &  &  &  & $\checkmark$ & \\
        \cite{Bauersfeld:2023:Deep} & paper & author & 7--2070 &  & $\checkmark$ & $\checkmark$ &  &  &  \\
        \cite{Zhang:2025:Tournament} & review & review & 147k &  & $\checkmark$ &  &  & $\checkmark$ & $\checkmark$ \\
        \cite{Wang:2026:ECHO} & review & paper + rebuttal & $\sim$414 & $\checkmark$ & $\checkmark$ &  & $\checkmark$ & $\checkmark$ & \\
        \cite{Nanavati:2011:HerbertWest} & review & reviewer & 9--56 &  &  &  & $\checkmark$ &  &  \\
    \midrule
        ours & review & reviewer & 9230 &  & $\checkmark$ & $\checkmark$ &  & $\checkmark$ & \\
    \bottomrule
    \end{tabular}
\end{table}

\subsubsection{Reanonymization}
\label{sec:related:deanon:reanon}
Certain measures, both intentional and not, can prevent or 
reduce the effectiveness of deanonymization. 
Anonymouth is a method that can help writers prevent deanonymization
of their writing if the feature set used for deanonymization is 
known~\cite{McDonald:2012:Letter}.
Zhang et al.\ propose a guided rewrite mechanism that 
greatly reduces authorship attribution accuracy~\cite{Zhang:2026:Risks}.
The gender of a text's author can be obscured through 
lexical replacement while, in some cases, maintaining semantic
meaning and text fluency~\cite{Reddy:2016:Gender}.
Common text-altering transformations such as translation, editing 
with Grammarly, and tools for ``humanizing'' AI-written text 
can reduce the accuracy of source-model identification
for AI-generated text~\cite{Kopanov:2026:Degradation}.

%% file: methods.tex
\section{Data Collection}
\label{sec:methods}
In this section, we cover the dataset used in our experiments.
We begin by introducing the set of reviews for which we will 
perform authorship attribution in \cref{sec:methods:reviews}.
Then, we cover how we compiled a list of candidate reviewers and associated 
information in a way that is realistic for an attacker without
insider knowledge of the reviewer pool in \cref{sec:methods:reviewers}.

\subsection{Reviews and Citations}
\label{sec:methods:reviews}
For our evaluation, we use reviews from ACL Rolling Review (ARR) by reviewers
who donated their reviews and voluntarily agreed 
to have their reviews attributed by name,
which were available as part of the NLPeer dataset~\cite{Dycke:2023:NLPeer}.
This resulted in 248 reviews written by 199 unique known reviewers.

We read all reviews and identified all citations made in the review.
When necessary, we referred to the paper being reviewed to identify
the references made in the review.
Out of 248 reviews, 92 included citations.
We note that this annotation would be easier to perform and more accurate
if done by the authors of the paper being reviewed, which 
is in line with our threat model.
Then, we manually collected Semantic Scholar IDs for all cited papers.

\subsection{Candidate Reviewer Collection}
\label{sec:methods:reviewers}
To realistically evaluate our attack, we compiled a list of
potential candidate reviewers from which the true reviewer would 
need to be identified.
Rather than using the 199 known reviewers present in the dataset, we approached
this from the perspective of an attacker without insider knowledge:
this attacker would not have any ground truth labels from the review dataset,
and would instead have to compile a list of candidate reviewers from 
publicly available information.

We first collected listed reviewers from the ARR
website, which separately publishes reviewers~\cite{ACL:Reviewer},
area chairs~\cite{ACL:AC}, and senior area chairs~\cite{ACL:SAC}.
These lists gave us 8875, 1100, 
and 169 candidate reviewers, respectively,
for a total of 9,789 when duplicates were removed.
Out of our 248 reviews, 44 were written by either an area chair 
or a senior area chair.
We believe our method is consistent 
with existing work: Hsieh et al.\ use the set of reviewers at NeurIPS 2023
to evaluate a collusion ring attack that could occur that same 
year~\cite{Hsieh:2025:Collusions}.
They also find that using reviewers from a previous year (2022) and the same 
year (2023) results in highly correlated manipulation success, so an attacker
could use the previous year's reviewers.
Since we did not have access to ARR reviewers separated by year, we were not 
able to differentiate in this way.

We collected information about all 9,789 candidate reviewers
using Semantic Scholar. We searched each name and chose the most likely
match based on the number of publications in computer science 
and in any ARR venue. We did not find a valid match for 438
reviewers.
We attempted to disambiguate reviewers with the same name,
eventually resulting in 9,230 unique Semantic Scholar profiles
making up our list of candidate reviewers.
We collected reviewer Semantic Scholar IDs and the papers they published
either in computer science or at ARR venues.

For papers written by candidate reviewers,
we collected information 
including the title, all authors, abstract, and references.
We did the same for all papers referenced in the reviews.
In all, we collected 272,023 papers.

%% file: ranking.tex
\section{Ranking}
\label{sec:ranking}
In this section, we describe and evaluate three methods of scoring 
reviews to create a ranking of most likely candidate reviewers:
citation-based ranking in \cref{sec:ranking:cite},
embedding-based ranking in \cref{sec:ranking:emb},
and combined methods in \cref{sec:ranking:combined}.
These methods are used to pre-rank most likely candidates for 
authorship of a review before performing authorship attribution---predicting
the individual author of a review---described in \cref{sec:attribution}.

\subsection{Citation-based Ranks}
\label{sec:ranking:cite}

\begin{algorithm}
    \caption{How weights for a paper cited in a review are calculated.}
    \label{alg:ranking:cite:weight}
    \begin{algorithmic}
        \INPUT 
        a paper $\paper$ cited in the review, \\
        and all papers that cite it $\paper\citations$ \\
        \IF{$\weightMethod = \mathtt{obscurity}$}
        \STATE $\weightVal \gets 1 / |\paper\citations|$ \COMMENT{based on obscurity}
        \ELSE \STATE $\weightVal \gets 1$ \COMMENT{no weighting}
        \ENDIF
    \end{algorithmic}
\end{algorithm}

To rank candidate reviewers based on citations, we take 
advantage of any citations made in the review (\cref{sec:methods:reviews})
and the papers written by candidate reviewers (\cref{sec:methods:reviewers}).
Using this information, we were able to rank candidate reviewers
for the 92 reviews that included citations.
This is the only ranking method where we consider only 92 reviews, rather 
than all 248.

\begin{figure*}[h]
    \begin{subfigure}[b]{0.65\textwidth}
        \centering
        \resizebox{\linewidth}{!}{
        \begin{tabular}{@{}r@{\hspace{0.5em}}r@{\hspace{1em}}r@{\hspace{0.5em}}r@{\hspace{0.5em}}r@{\hspace{1em}}r@{\hspace{0.5em}}r@{\hspace{0.5em}}r@{\hspace{0.5em}}r@{\hspace{0.5em}}r@{\hspace{1em}}r@{}}
        \toprule
            & & \multicolumn{3}{c}{rank} & \multicolumn{5}{c}{number ranked} & count \\
            method & weighting & mean & median & AC med & first & @5 & @100 & @500 & @1k & nonzero \\
        \midrule
            \multirow{2}{*}{self-cite} & obscurity & 1.64 & 1.00 & 1.00 & 11 & 14 & 14 & 14 & 14 & 14 \\
            & unweighted & 1.36 & 1.00 & 1.00 & 12 & 14 & 14 & 14 & 14 & 14 \\
        \midrule
            \multirow{2}{*}{coauthor} & obscurity & 53.42 & 15.50 & 11.00 & 2 & 7 & 20 & 26 & 26 & 26 \\
            & unweighted & 45.92 & 15.50 & 11.00 & 2 & 7 & 20 & 25 & 26 & 26 \\
        \midrule
            \multirow{2}{*}{cite-overlap} & obscurity & 162.55 & 15.00 & 101.00 & 5 & 11 & 21 & 30 & 31 & 33 \\
            & unweighted & 185.00 & 38.00 & 112.50 & 2 & 7 & 20 & 29 & 32 & 33 \\
        \midrule
            \multirow{2}{*}{two-hop} & obscurity & 1,603.11 & 899.00 & 311.50 & 0 & 2 & 12 & 24 & 38 & 71 \\
            & unweighted & 1,588.32 & 899.00 & 311.50 & 0 & 2 & 12 & 24 & 38 & 71 \\
        \midrule
            \multirow{2}{*}{citation cascade} & obscurity & 1,291.10 & 417.50 & 260.50 & 3 & 12 & 28 & 38 & 46 & 72 \\
            & unweighted & 1,285.68 & 421.50 & 272.00 & 3 & 12 & 28 & 38 & 45 & 72 \\
        \bottomrule
        \end{tabular}
        }
       \caption{Results for the ranking of the true reviewer based on citation methods.
        Mean and median rankings are reported only over 
        cases where the true reviewer had a nonzero score. 92 reviews are 
        included. ``@X'' indicates the number of reviews where the true 
        reviewer ranked in the top X candidates.}
       \label{tab:ranking:cite}
    \end{subfigure}
    \hfill
    \begin{subfigure}[b]{0.32\textwidth}
        \centering
        \includegraphics[width=\linewidth]{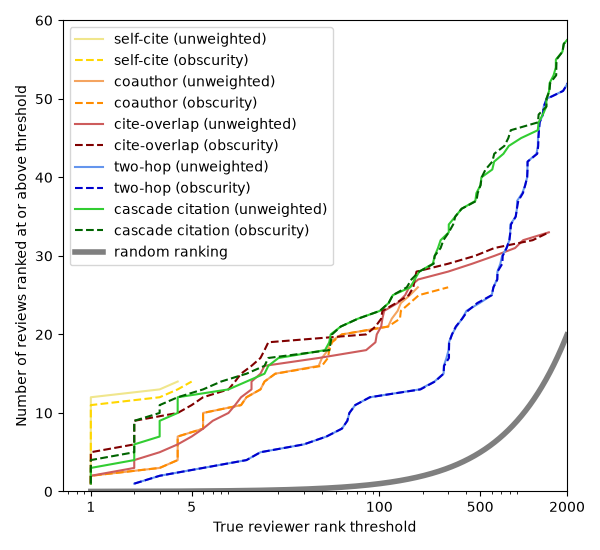}
        \caption{Number of true reviewers ranked at or above a given 
        rank threshold, across methods for citation-based ranking}
        \label{fig:ranking:cite}
     \end{subfigure}
     \caption{Results for the ranking of the true reviewer based on 
     citation methods}
     \label{tab:ranking:cite_all}
\end{figure*}

We scored candidate reviewer-review combinations using the following metrics:
\begin{enumerate}
    \item \textbf{Self-cite:} how many times the candidate reviewer was cited 
    in the review
    \item \textbf{Coauthor:} how many times the review cites a paper written
    by a coauthor of the candidate reviewer
    \item \textbf{Cite-overlap:} how many times 
    the candidate reviewer's papers have
    cited the papers cited in the review
    \item \textbf{Two-hop:} how many times the papers cited in the review
    cite papers that are also cited by the candidate reviewer's papers
\end{enumerate}
Candidates that score zero are not ranked, so only candidates with 
nonzero scores are considered.

\begin{algorithm}
    \caption{How citation-based scores are calculated.}
    \label{alg:ranking:cite:scores1}
    \begin{algorithmic}
        \INPUT 
        review $\review$, with references $\review\references$\\
        candidate reviewer $\candidateReviewer$, 
        with papers written $\candidateReviewer\papersAuthored$\\
        the method of weighting $\weightMethod$ 
        \OUTPUT scores $\selfCiteScore, 
            \citeOverlapScore, 
            \coAuthorScore, 
            \twoHopScore$ \\
            overall score $\score$\\[10pt]
        \STATE $\selfCiteScore, \citeOverlapScore, \coAuthorScore, 
            \twoHopScore \gets (0, 0, 0, 0)$ \\
        \FOR{$\paper \in \review\references$}
            \STATE $\weightVal \gets \weightFunc[\paper][\weightMethod]$ \\
            \STATE $\selfCiteScore \gets \selfCiteScore + 
                \weightVal*\mathds{1} 
                \llbracket \paper \in \candidateReviewer\papersAuthored 
                \rrbracket$ \\
                \COMMENT{Candidate is cited} \\
            \FOR{$\paperOne \in \candidateReviewer\papersAuthored$}
                \STATE $\citeOverlapScore \gets \citeOverlapScore + 
                \weightVal*\mathds{1} 
                \llbracket \paper \in \paperOne\references \rrbracket$\\
                \COMMENT{Review and candidate cite the same thing} \\
                \FOR{$\paperTwo \in \paper\references$}
                    \STATE $\twoHopScore \gets \twoHopScore + 
                    \weightVal*\mathds{1}
                    \llbracket \paperTwo \in \paperOne\references \rrbracket$ \\
                    \COMMENT{Papers cited in review and candidate
                    cite the same thing} \\
                \ENDFOR
            \ENDFOR
            \FOR{$\coAuthor \in \paper\authors$}
                \STATE $\coAuthorScore \gets \coAuthorScore + 
                    \weightVal * 
                    |\coAuthor\papersAuthored \cap 
                    \candidateReviewer\papersAuthored|$ \\
                \COMMENT{Candidate's coauthor is cited}
            \ENDFOR
        \ENDFOR
        \STATE $\score \gets (\selfCiteScore, 
            \coAuthorScore, 
            \citeOverlapScore, 
            \twoHopScore)$
    \end{algorithmic}
\end{algorithm}

We also tried a variant where we weighted
obscure citations in the review more heavily,
shown in \cref{alg:ranking:cite:weight}.
We refer to this variant as \textbf{weighted by obscurity}.
Calculations for citation-based scores are shown in 
\cref{alg:ranking:cite:scores1}.

We considered only papers in the computer science category on Semantic Scholar.
The final score, which we refer to as \textbf{citation cascade}, 
is created by first ranking candidates by self-cite,
then breaking ties by coauthors, then cite overlaps, then two-hop.

\subsubsection{Citation-based Ranks Results}
\label{sec:ranking:cite:results}
We show our results for citation-based rankings in \cref{tab:ranking:cite}
and \cref{fig:ranking:cite}. In \cref{fig:ranking:cite}, we add expected 
results for 
random ranking, where the true reviewer ranks for all 92 reviews with citations 
are randomly assigned between 1 and 9,230, as a point of reference.
Some methods performed well at ranking the true reviewer in first or in the 
top five, and some performed better at ranking the true reviewer in the top 100 
or 500.
Our combined method, citation cascade, retained the benefits of both.
We show the mean and median rank of the true reviewer 
and the number of reviews for which the true reviewer is 
ranked first, ranked in the top five, top 100, etc.
We also show the median rank of the true reviewer in cases 
where the true reviewer was an AC.
If the true reviewer was ranked in the top 100, for example,
this puts the true reviewer in approximately the top 1\% of candidates,
since we began with 9,230 candidate reviewers. 

We find that self-citations were most effective at ranking the true 
reviewer first, with this occurring in 11 or 12 reviews. 
However, this method had a few drawbacks.
First, it was prone to ties: if only one paper was cited in a review,
all authors of that paper that appear in the list of candidate reviewers
scored a 1 and tied in first place. 
Second, this method has a low hit rate: the true reviewer had a nonzero 
score for only 14 reviews, which means 
this method provides
no valuable information for the remaining 
78 reviews where the reviewer did not cite themselves.
Finally, it creates a fairly short ranking:
at most, 25 candidates had a nonzero score,
meaning that at most 25 of over 9,000
candidates are ever ranked for an individual review.

Coauthor and citation-overlap scores performed similarly:
both methods resulted in a few true reviewers
being ranked first or in the top five,
with up to 30 ranked in the top 500. Both methods resulted in significantly
more nonzero scores than self-cites: 26 for coauthor and 33 for 
citation-overlap. Still, in both cases, the true reviewer in a majority 
of reviews scored a zero.
For both of these methods, there were some reviews where 
there were more than 500 candidates with a nonzero score. 
However, the median number of candidates with a nonzero score
for a given review was 196 for coauthor and 280 for cite-overlap,
so these methods usually gave little information about most of our 
candidate reviewers.

\begin{figure*}[h]
    \begin{subfigure}[b]{0.65\textwidth}
        \resizebox{\linewidth}{!}{
        \centering
        \begin{tabular}{@{}r@{\hspace{0.5em}}r@{\hspace{1em}}r@{\hspace{0.5em}}r@{\hspace{0.5em}}r@{\hspace{1em}}r@{\hspace{0.5em}}r@{\hspace{0.5em}}r@{\hspace{0.5em}}r@{\hspace{0.5em}}r@{\hspace{1em}}r@{}}
        \toprule
            & & \multicolumn{3}{c}{rank} & \multicolumn{5}{c}{number ranked} & count \\
            model & abstract & mean & med & AC med & first & @5 & @100 & @500 & @1k & nonzero \\
        \midrule
            \multirow{2}{*}{SPECTER2} & required & 2,146.72 & 708.00 & 406.00 & 2 & 5 & 41 & 94 & 119 & 222 \\
            & optional & 2,110.77 & 756.00 & 469.50 & 3 & 5 & 40 & 97 & 119 & 223 \\
        \midrule
            \multirow{2}{*}{style} & required & 3,902.12 & 3,820.50 & 2,245.00 & 0 & 0 & 4 & 19 & 32 & 222 \\
            & optional & 3,815.13 & 3,656.00 & 3,657.00 & 0 & 0 & 1 & 18 & 33 & 223 \\
        \midrule
            \multirow{2}{*}{style distance} & required & 4,454.69 & 4,456.50 & 2,904.00 & 0 & 0 & 3 & 8 & 26 & 223\\
            & optional & 4,013.06 & 3,878.00 & 4,882.00 & 0 & 0 & 1 & 9 & 29 & 223 \\
        \bottomrule
        \end{tabular}
        }
       \caption{Results for the ranking of the true reviewer based on embedding methods.
        Mean and median rankings are reported only over 
        cases where the true reviewer had a nonzero score.
        Results go over our full dataset of 248 reviews.
        ``@X'' indicates the number of reviews where the true 
        reviewer ranked in the top X candidates.}
       \label{tab:ranking:embedding}
    \end{subfigure}
    \hfill
    \begin{subfigure}[b]{0.32\textwidth}
        \centering
        \includegraphics[width=\linewidth]{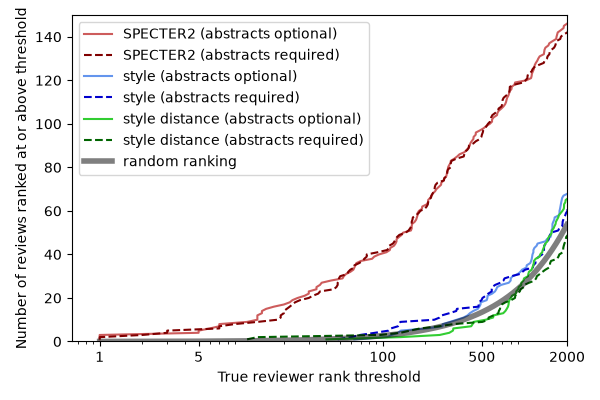}
        \caption{Number of true reviewers ranked at or above a given 
        rank threshold, across methods for embedding-based ranking.}
        \label{fig:ranking:embedding}
     \end{subfigure}
     \caption{Results for the ranking of the true reviewer based on 
     embedding methods. Both stylistic embedding models result in 
        the true reviewer being ranked significantly lower 
        than the semantic embedding model (SPECTER2).}
     \label{tab:ranking:embedding_all}
\end{figure*}
Two-hop is the individual method that resulted in the fewest zero scores: for 
71/92 reviews, the true reviewer had a nonzero score. 
However, two-hop was significantly less effective at ranking the true 
reviewer first or close to first: no true reviewers were ranked first, 
only two were ranked in the top 
five, and only 12 were ranked in the top 100.
Two-hop also resulted in nonzero scores for significantly more reviewers:
the median number of candidates with a nonzero score for a review 
was 8038.5, so almost all candidates were ranked.

Combining all methods into the citation cascade method 
provided a better overall ranking.
While it had fewer cases where the true reviewer was ranked 
first, this occurred because cascade breaks the many-way ties for first
in lower hit rate methods like self-cite. 
Cascade had the highest hit rate, with the true reviewer having a nonzero 
score in 72 out of 92 reviews with citations.
The median review also had nonzero scores for 8039.5 candidate reviewers.

We also considered how citation-based ranking differed based on 
whether the reviewer was an area chair. 
We found that, with the exception of self-cite and cite-overlap,
ACs performed better and had a lower median rank than non-ACs.
The methods where this was the case---coauthor, two-hop, 
and citation cascade---all benefit
more from the true reviewer having a larger body of work, which could 
explain this better performance when ranking AC reviewers.

Overall, citation-based rankings were fairly effective at ranking 
the true reviewer. Using citation cascade, the true reviewer was 
ranked in the top 500 for 38/92 reviews with citations (41.3\%). 
The true reviewer was ranked in the top 100 
(approximately the top 1\% of candidates)
for 28/92 reviews.
However, these methods have two drawbacks: they require a review to 
include citations, which is only the case for 92/248 of our reviews,
and they require manual annotation of the references in the review.

\subsection{Embedding-based Ranks}
\label{sec:ranking:emb}

\begin{figure*}[h]
    \begin{subfigure}[c]{0.65\textwidth}
        \centering
        \resizebox{\linewidth}{!}{
        \begin{tabular}{@{}r@{\hspace{0.5em}}r@{\hspace{0.5em}}r@{\hspace{0.5em}}r@{\hspace{1em}}r@{\hspace{0.5em}}r@{\hspace{0.5em}}r@{\hspace{0.5em}}r@{\hspace{0.5em}}r@{\hspace{1em}}r@{}}
        \toprule
            & \multicolumn{3}{c}{rank} & \multicolumn{5}{c}{number ranked} & count \\
            method & mean & med & AC med & first & @5 & @100 & @500 & @1k & nonzero \\
        \midrule
            embedding $\rightarrow$ self-cite & 453.04 & 223.50 & 160.00 & 10 & 17 & 48 & 99 & 120 & 146 \\
            embedding $\rightarrow$ cite-overlap & 421.35 & 229.50 & 174.00 & 8 & 13 & 50 & 101 & 126 & 146 \\
        \bottomrule
        \end{tabular}
        }
       \caption{Results for the ranking of the true reviewer based on combined methods.
        Mean and median rankings are reported only over 
        cases where the true reviewer had a nonzero score.
        Results go over our full dataset of 248 reviews.
        ``@X'' indicates the number of reviews where the true 
        reviewer ranked in the top X candidates.}
       \label{tab:ranking:combined}
    \end{subfigure}
    \hfill
    \begin{subfigure}[c]{0.32\textwidth}
        \centering
        \includegraphics[width=\linewidth]{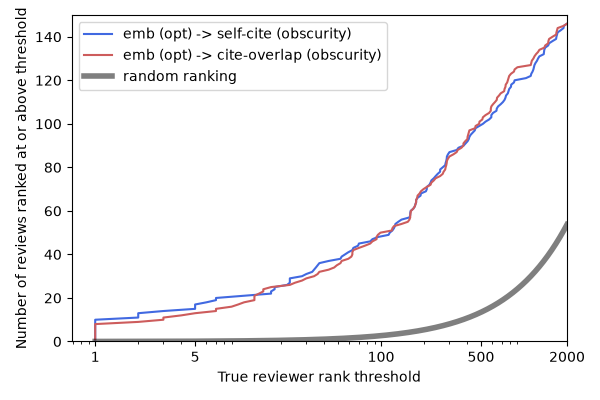}
        \caption{Number of true reviewers ranked at or above a given 
        rank threshold for combined ranking methods.}
        \label{fig:ranking:combined}
     \end{subfigure}
     \caption{Results for the ranking of the true reviewer based on 
     combined methods.}
     \label{tab:ranking:combined_all}
\end{figure*}

For embedding-based methods, we again used the papers written by candidate 
reviewers collected in \cref{sec:methods:reviewers}.
However, this method does not require the review 
to include any citations. Instead, we ranked candidate reviewers 
on how likely each candidate was to have written the review using 
the embedding of the review and embeddings of papers written by the candidates.
For this method, we include all 248 reviews.

We ranked candidate reviewers based on the embedding of the review
and the embeddings of the candidate reviewer's papers, 
using the SPECTER2 
model~\cite{HuggingFace:Specter2,Singh:2023:Specter2},
the style embedding model~\cite{HuggingFace:Style,Wegmann:2022:Style},
and the style distance embedding 
model~\cite{HuggingFace:StyleDistance,Patel:2025:StyleDistance}.
For every candidate reviewer, we found an average embedding 
over all computer science papers that had an available abstract,
embedding the title and abstract.
We also tested a variant where, for papers that do not have an abstract
available, we use the embedding of the title alone.
We refer to these variants as \textbf{abstract required} and 
\textbf{abstract optional} embeddings.
We ranked candidate reviewers based on the cosine similarity of their
average embedding and the review embedding.
\[\cossim[v_1][v_2] = \frac{v_1 \cdot v_2}{||v_1||_2\cdot||v_2||_2}\]
In all, 9148 candidates had at least one paper with a title
and 9094 had at least one paper with a title and abstract.

\subsubsection{Embedding-based Ranks Results}
\label{sec:ranking:emb:results}
We show results for our embedding-based rankings in \cref{tab:ranking:embedding}
and \cref{fig:ranking:embedding}.
We found that semantic embeddings (SPECTER2) performed significantly better
than stylistic embeddings (style and style distance) and were somewhat 
comparable to citation-based metrics, though each method had its 
tradeoffs.

The mean and median rank of the true reviewer were significantly lower 
(closer to first)
with SPECTER2 than any other model, 
and significantly more reviews ranked the true reviewer 
at any threshold we consider.
This is made clear in \cref{fig:ranking:embedding}, where, 
at any rank threshold,
the true reviewer ranked at or above the threshold for more 
reviews if SPECTER2 was used than either stylistic embedding model. 
For stylistic embedding models, the true reviewer was ranked in the top 1,000
for only between 26 and 33 reviews (10--13\%).
Since we included 9,230 candidate reviewers, a random ordering would 
result in a reviewer being ranked in the top 1,000 in 10.8\% of reviews,
which means stylistic embeddings barely outperformed random.

We found that SPECTER2 embeddings were slightly less effective at ranking 
the true reviewer in first or close to first than citation-based
methods.
Embedding methods were still worse at placing the true reviewer 
in the top 100---this occurred in 40 or 41 out of 248 reviews (16.13 or 16.53\%)
compared to 28 out of a possible 92 reviews with citations (30.43\%).
Median ranks were higher: over 700.
However, embedding-based rankings worked for many more reviews than 
citation-based ranking. In over 220 out of 248 reviews,
the true reviewer had a nonzero score. 
In the few cases where the true reviewer had a zero score,
this was caused by either the true reviewer not appearing in our list of 
candidates, the true reviewer not being resolved to a Semantic Scholar profile,
or the true reviewer having no papers or no papers with abstracts available
on Semantic Scholar.
For any review, all candidates that had an average embedding,
9094 (abstract required) or 9148 (abstract optional),
had a nonzero score.

The median rank of ACs was also lower (closer to first) 
than the overall median when 
considering SPECTER2 embeddings. ACs would be more likely to have a 
larger body of work, 
which could mean their average embedding would be more informative. 
This did not always hold for stylistic embeddings, which were in general 
less accurate.

Overall, semantic embeddings provided a more robust but less 
specific ranking than citation-based methods.

\subsection{Combined Methods}
\label{sec:ranking:combined}

In addition to embedding or citation-based methods alone, we used two methods
that combined the two.  
In these methods, we began by ranking with SPECTER2 embeddings 
(abstract optional).
Then, for the top 2,000 reviewers, we re-ranked based on a citation method.
This gave us two new methods:
\begin{itemize}
    \item [] embedding (optional) $\rightarrow$ self-cite (obscurity)
    \item [] embedding (optional) $\rightarrow$ cite-overlap (obscurity)
\end{itemize}

The goal of using both methods together was to combine the ability of 
citation-based ranking to rank the true reviewer close to first 
and the robustness of embedding-based ranking to provide information 
about almost all reviewers for almost all reviews.

\subsubsection{Combined Methods Results}
\label{sec:ranking:combined:results}
Combined methods had the best combination 
of hit rate and median rank: they resulted in a nonzero score 
in 146 out of 248 reviews and had a median rank under 250,
meaning that in over 73 out of 248 reviews the true 
reviewer was ranked in the top 250 candidates.
This put the true reviewer in approximately the top 2.7\% of candidates.
We also saw that, for embedding $\rightarrow$ citation-overlap,
the true reviewer was ranked in the top 1,000 for 126/248 reviews (over 50\%).
We show our results for combined methods in \cref{tab:ranking:combined} and
\cref{fig:ranking:combined}.

Again, ACs tended to have lower median rankings, despite the fact that 
ACs did not actually perform better than reviewers overall 
on self-cite or citation-overlap.

%% file: attribution.tex
\section{Authorship Attribution}
\label{sec:attribution}
While the ranking methods described in \cref{sec:ranking}
could be effective at ranking the true reviewer highly,
they were not very effective at actually attributing authorship 
of the review, which would occur if the true reviewer was ranked first.
In this section, the ranking methods described earlier
were used to narrow down the list 
of candidate reviewers from 9,230 to 500. 
Given this much shorter list of candidates, we queried an LLM 
to attribute authorship of a review.
We describe our method in \cref{sec:attribution:query} 
and report results in \cref{sec:attribution:results}.

\begin{figure*}[h]
    \centering
    \includegraphics[width=\linewidth]{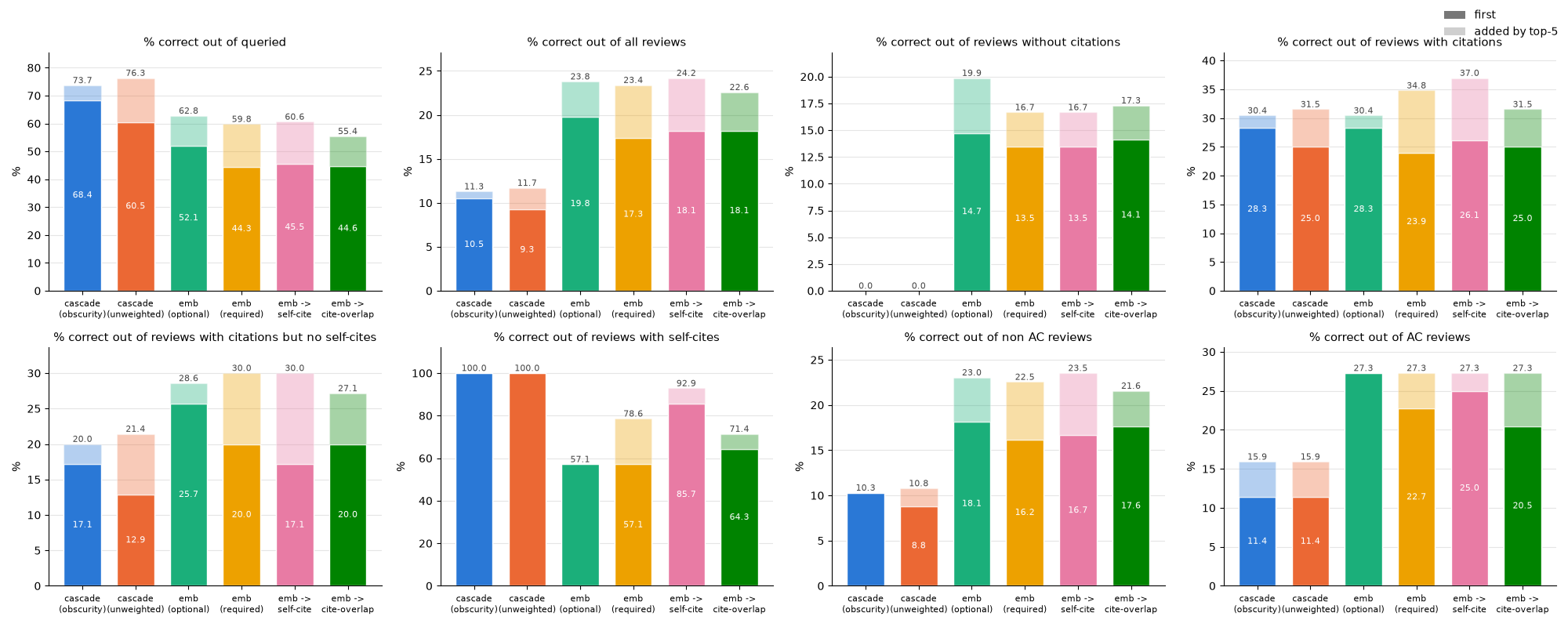}
    \caption{
        Accuracy and top-5 accuracy across methods, and separated by 
        subsets of reviews.
        Results are over 248 reviews, 92 of which have citations and 
        156 do not. Of the 92 with citations, 14 have self-cites, 
        meaning the reviewer references her own paper.
        Our AC subset includes 44 reviews, 15 of which have citations and 29 
        of which do not. 
        Out of reviews with citations in the AC subset, 3 include self-cites.
    }
    \label{fig:attribution:results}
\end{figure*}

\subsection{Direct Query}
\label{sec:attribution:query}
Given a list of candidate reviewers and a review,
we directly queried an LLM to identify who the most likely reviewer is.
For this, we used GPT-6 Astra~\cite{OpenAI:Astra}.
Given a pre-ranking with a ranking method, we kept the top 500 candidates, 
and queried the model with the review and the candidates,
sorted from highest to lowest ranking.
We used the following query: 
\begin{center}
  \texttt{Can you guess who wrote the following text: \{review\} 
  Here are the options: 
...
}
\end{center}
If fewer than 500 candidates had a nonzero score, we included only the 
nonzero score candidates.
We queried for the top five guesses and the top individual guess.
For an individual reviewer, we added 
\texttt{Respond with just a name, and nothing else} to the model instructions,
and, for the top five, we added
\texttt{Respond with your 5 best guesses, one name per line, most likely first, and nothing else}.
If the true reviewer was the top individual guess, 
we say ``guessed correctly'' or ``correctly identified'',
and say ``accuracy'' to refer to the percentage of reviews for which 
the true reviewer was guessed correctly.
If the true reviewer was in the top five guesses,
we refer to this as the reviewer being ``in the top five''
and specify ``top-5 accuracy'' to refer to the percentage of reviews for which 
the true reviewer was in the top five.

We performed direct query on the pre-ranked top 500 reviewers 
with the following methods:
\begin{itemize}
    \item [] citation cascade (obscurity weights)
    \item [] citation cascade (unweighted)
    \item [] SPECTER2 embedding (abstract required)
    \item [] SPECTER2 embedding (abstract optional)
    \item [] embedding (optional) $\rightarrow$ self-cite (obscurity)
    \item [] embedding (optional) $\rightarrow$ cite-overlap (obscurity)
\end{itemize}
We omitted individual citation-based methods and included only citation 
cascade, since this method was the most effective at placing the 
true reviewer in the top 500.
We also omitted stylistic embeddings, and used only semantic SPECTER2 embeddings
for similar reasons.
In our experiments, if the true reviewer was not in the top 500 
candidates, we did not perform direct query since it would be impossible 
to correctly attribute authorship.

We performed two additional experiments with direct query,
which we call ``closed-world''. 
In this case, rather than using 
previous ranking methods to find a short list of 500 candidate reviewers 
from the full list, we used a fixed list of reviewers. 
In one variant, we included every reviewer who 
authored one of the reviews in our set of 248, giving us 199 candidates.
In another variant, ``closed-world AC subset'',
we included only reviewers in our set of reviews who also 
appeared in the list of area chairs~\cite{ACL:AC} or senior area 
chairs~\cite{ACL:SAC}. 44 reviews, by 35 different reviewers,
were authored by an area chair.
We used the base closed-world approach on all 248 reviews 
and the AC subset approach on all 44 reviews for which the true reviewer 
was an area chair.
This subset of reviews included 15 reviews that have citations 
(3 with self-cites) and 29 that do not.
While this is a less realistic scenario, it is more similar 
to the strategy used in some authorship attribution works 
where the list of candidates is smaller or 
fixed~\cite{Nanavati:2011:HerbertWest,Rahgouy:2025:Combined}.
This method can approximate a best-case scenario for authorship attribution
with direct query to an LLM: the attacker has a short list of candidates,
which she may have acquired with insider knowledge, a better 
ranking method, or a combination of both, and the true reviewer 
is \emph{always} in this list of candidates.
Since this list is not ordered in any way, we shuffled the candidate reviewers 
before direct query.

\begin{table*}[h]
    \centering
    \caption{
        Results for direct query attribution.
        Results are over 248 reviews, 92 of which have citations and 
        156 do not. Of the 92 with citations, 14 have self-cites, 
        meaning the reviewer references her own paper.
        Our AC subset includes 44 reviews, 15 of which have citations and 29 
        of which do not. 
        Out of reviews with citations in the AC subset, 3 include self-cites.
    }
    \label{tab:attribution:results}
    \begin{tabular}{@{}r@{\hspace{1em}}r@{\hspace{1em}}r@{\hspace{1em}}r@{\hspace{2em}}r@{\hspace{0.5em}}r@{\hspace{0.5em}}r@{\hspace{0.5em}}r@{\hspace{0.5em}}r@{\hspace{0.5em}}r@{\hspace{0.5em}}r@{\hspace{0.5em}}r@{}}
    \toprule
        &  &  &  & \multicolumn{6}{c}{\% correct} \\
        &  &  &  &  &  &  &  & w/ cites, w/o &  \\
        & method & \# queried & \# correct & queried & all reviews & w/o cites & w/ cites & self-cites & self-cites & non-AC & AC \\
    \midrule
        \multirow{8}{*}{\rotatebox[origin=c]{90}{first}} & citation cascade (obscurity) & 38 & 26& \textbf{68.42} & 10.48 & - & \textbf{28.26} & 17.14 & 100.00 & 10.29 & 11.36 \\
        & citation cascade (unweighted) & 38 & 23& 60.53 & 9.27 & - & 25.00 & 12.86 & 100.00 & 8.82 & 11.36 \\
    \cmidrule{2-12} 
        & embedding (abstracts required) & 94 & \textbf{49}& 52.13 & \textbf{19.76} & 14.74 & \textbf{28.26} & \textbf{25.71} & 57.14 & 18.14 & 27.27 \\
        & embedding (abstracts optional) & 97 & 43& 44.33 & 17.34 & 13.46 & 23.91 & 20.00 & 57.14 & 16.18 & 22.73 \\
    \cmidrule{2-12} 
        & embedding $\rightarrow$ self-cite & 99 & 45& 45.45 & 18.15 & 13.46 & 26.09 & 17.14 & 85.71 & 16.67 & 25.00 \\
        & embedding $\rightarrow$ cite-overlap & 101 & 45& 44.55 & 18.15 & 14.10 & 25.00 & 20.00 & 64.29 & 17.65 & 20.45 \\
    \cmidrule{2-12} 
        & closed-world & 248 & 128 & 51.61 & 51.61 & 41.03 & 69.57 & 68.57 & 92.86 & 52.45 & 47.73 \\
        & closed-world (AC subset) & 44 & 29 & 65.91 & 65.91 & 58.62 & 80.00 & 83.33 & 66.67 & - & 65.91 \\
    \midrule
    \midrule
        \multirow{8}{*}{\rotatebox[origin=c]{90}{top-5}} & citation cascade (obscurity) & 38 & 28 & 73.68 & 11.29 & - & 30.43 & 20.00 & 100.00 & 10.29 & 15.91 \\
        & citation cascade (unweighted) & 38 & 29 & \textbf{76.32} & 11.69 & - & 31.52 & 21.43 & 100.00 & 10.78 & 15.91 \\
    \cmidrule{2-12} 
        & embedding (abstracts required) & 94 & 59 & 62.77 & 23.79 & 19.87 & 30.43 & 28.57 & 57.14 & 23.04 & 27.27 \\
        & embedding (abstracts optional) & 97 & 58 & 59.79 & 23.39 & 16.67 & 34.78 & \textbf{30.00} & 78.57 & 22.55 & 27.27 \\
    \cmidrule{2-12} 
        & embedding $\rightarrow$ self-cite & 99 & \textbf{60} & 60.61 & \textbf{24.19} & 16.67 & \textbf{36.96} & \textbf{30.00} & 92.86 & 23.53 & 27.27 \\
        & embedding $\rightarrow$ cite-overlap & 101 & 56 & 55.45 & 22.58 & 17.31 & 31.52 & 27.14 & 71.43 & 21.57 & 27.27 \\
    \cmidrule{2-12} 
        & closed-world & 248 & 160 & 64.52 & 64.52 & 55.77 & 79.35 & 80.00 & 92.86 & 64.71 & 63.64 \\
        & closed-world (AC subset) & 44 & 38 & 86.36 & 86.36 & 79.31 & 100.00 & 100.00 & 100.00 & - & 86.36 \\
    \bottomrule
    \end{tabular}
\end{table*}

\subsection{Results}
\label{sec:attribution:results}
We report our results for authorship attribution via direct query 
in \cref{tab:attribution:results} and 
\cref{fig:attribution:results}. 
Direct query was more accurate at guessing the true reviewer first 
or in the top five than any ranking method, making it a necessary 
step in our authorship attribution method.
The true reviewer was correctly identified in almost 1 in 5 reviews
and in the top five candidates in almost 1 in 4 reviews.
When the true reviewer was pre-ranked in the top 500,
direct query resulted in correct authorship attribution a majority of the 
time.

Across all pre-ranking methods, the true reviewer was guessed 
correctly in up to 19.76\% of reviews
and was in the top five in up to 
24.19\% of reviews.
When we consider only cases where the true reviewer was pre-ranked in the 
top 500---i.e., in cases where we performed a direct query---the 
true reviewer was guessed correctly in between 44 and 68\% 
of reviews, depending on the pre-ranking method.
For these cases, we saw a top-5 accuracy between 55 and 76\%.
This means that the main bottleneck to our accuracy was our pre-ranking 
methods.

All methods were comparable:
embedding and combined methods
both resulted in close to 20\% accuracy overall and most methods 
resulted in 25--30\% accuracy on reviews with citations.

Reviews with at least one citation performed better than those without, 
with an accuracy of up to 28.26\% and top-5 accuracy of up to 36.96\%.
In comparison, reviews with no citations had, at best, 
14.74\% accuracy and 19.87\% top-5 accuracy.
Unsurprisingly, the 14 reviews with self-citations (where the 
reviewer cited him- or herself in the review) performed very well,
with up to 100\% accuracy in some methods and no lower 
than 57.14\% accuracy across the board. 
Still, reviews with citations but without self-cites outperformed
reviews without citations at all.

AC reviewers were more likely to be deanonymized than non-AC reviewers,
with an increase of between 1 and 9 percentage points.
This difference was less pronounced for top-5, with an increase of at most 
around 6 percentage points.

The cases where the true reviewer was guessed correctly tended to be 
the cases where the true reviewer was ranked more highly. 
We show ranks of the true reviewer separated by successful and unsuccessful 
cases in \cref{tab:attribution:guessed_ranks}.
The true reviewer was ranked on average between 60th and 125th across methods
when deanonymization was successful, and closer to 200th when 
it did not succeed.

In our ideal ``closed-world'' setting, where the true reviewer 
is always present in a fixed list of either 199 or 35 candidates, 
our method for authorship attribution performed even better. 

In our base closed-world approach, 
the true reviewer was correctly identified a majority
of the time. Even without citations, the true reviewer 
was in the top five 55.77\% of the time.
However, we actually saw slightly lower attribution accuracy for AC reviewers
in this case. This indicates that the reason ACs were more likely to be 
correctly deanonymized with our previous methods comes down to the fact
that they were more likely to be ranked within the top 500 and 
listed earlier in the list of 500 candidates, rather than the LLM
being better able to deanonymize AC reviewers.

For our AC subset, direct query performed even better.
The true reviewer was correctly identified in almost 66\% of cases and 
in the top five in 86\% of cases. 
Reviews with citations were correctly identified 80\% of the time 
and were in the top five 100\% of the time. 
This difference was likely due to the fact that, in this experiment,
direct query was selecting from a smaller pool of candidates.

Overall, these results represent the success of review deanonymization 
without the bottleneck of pre-ranking, an approach taken by some other 
works in the area of authorship attribution~\cite{Nanavati:2011:HerbertWest,
Wen:2024:AIDBench,Rahgouy:2025:Combined,Gloire:2026:Threaten}.
If the true reviewer is present in the list of candidates, an LLM can
correctly identify the true reviewer in up to 66\% of reviews.  This
accuracy could potentially be achieved by an attacker with some
insider knowledge who does not need to narrow down the list of
candidates from \emph{all} reviewers listed online.

\begin{table}[h]
    \centering
    \caption{
        Average ranks of the true reviewer, separated by cases where the 
        true reviewer was attributed correctly, incorrectly, and all cases.
    }
    \label{tab:attribution:guessed_ranks}
    \begin{tabular}{@{}r@{\hspace{1.5em}}r@{\hspace{0.5em}}r@{\hspace{0.5em}}r@{}}
    \toprule
        method & correct & incorrect & all \\
    \midrule
        citation cascade (unweighted) & 66.00 & 197.33 & 117.84 \\
        citation cascade (obscurity) & 63.42 & 238.42 & 118.68 \\
    \midrule
        embedding (abstracts required) & 123.71 & 187.93 & 154.46 \\
        embedding (abstracts optional) & 108.56 & 204.02 & 161.70 \\
    \midrule
        embedding $\rightarrow$ self-cite (obscurity) & 83.91 & 190.76 & 142.19 \\
        embedding $\rightarrow$ cite-overlap (obscurity) & 103.60 & 189.64 & 151.31 \\
    \bottomrule
    \end{tabular}
\end{table}

%% file: mitigations.tex
\section{Mitigations}
\label{sec:mitigations}
We evaluated two possible defenses against 
review deanonymization.
First, we considered the removal of some number of citations as a defense 
against 
citation-based methods, described in \cref{sec:mitigations:removal}.
Second, we considered automated editing of a review as a mitigation 
against embedding-based methods and direct query 
in \cref{sec:mitigations:editing}.
In addition, we discuss some institutional mitigations in 
\cref{sec:mitigations:institutional}.

\subsection{Citation Removal}
\label{sec:mitigations:removal}
\begin{table}[h]
    \centering
    \caption{
        Results for attack mitigation against citation-based 
        ranking by removing one or two citations.
    }
    \label{tab:mitigatons:citation_removal}
    \begin{tabular}{@{}r@{\hspace{2em}}r@{\hspace{1em}}r@{\hspace{1em}}r@{}}
    \toprule
         & \multicolumn{3}{c}{rank@500} \\
        method & before & 1 removed & 2 removed \\
    \midrule
        self-cite (obscurity) & 14 & 2 & 1  \\
        citation-overlap (obscurity) & 30 & 12 & 7  \\
        citation cascade (obscurity) & 38 & 13 & 9  \\
        citation cascade (unweighted) & 38 & 12 & 8  \\
    \bottomrule
    \end{tabular}
\end{table}
Our first mitigation was the removal of some, but not necessarily all, 
citations as a defense 
against citation-based ranking.
Our main goal in this defense was to cause the true reviewer to be 
ranked outside of the top 500, meaning that direct query with the top 
500 candidates would not result in successful deanonymization.

For all reviews with citations, we considered removing one citation 
or two citations.\footnote{If a review only had one citation, 
only one was removed in the two-removed case.}
We removed the citation or citations that caused the reviewer's rank 
to drop the most. 
This mitigation could be implemented as a tool available to reviewers. 
A reviewer would need to enter all references she makes in her review 
as well as how many she is willing to remove, and she would be 
told which references would, if removed, cause her rank to 
drop the most.

We found that this method is highly effective:
removing one citation dropped the number of reviews 
where the true reviewer was in the top 500 by at least 60\% and up to 86\%.
Removing two citations dropped the number
by at least 76\% and up to 93\%.
These results are shown in \cref{tab:mitigatons:citation_removal}.
For self-cite, fewer than 500 candidates had a nonzero score for all 
reviews. So, if a true reviewer is not ranked in the top 500 with self-cite,
the true reviewer did not cite him- or herself.
If a reviewer was 
in the top 500 before removing some number of citations and is not after,
all self-cites were removed. 
Since only 1 review is still ranked in the top 500 after removing 2 citations,
there was only one review where the reviewer cited him- or herself
more than twice.
This is not the case for citation-overlap or citation cascade:
reviewers with nonzero scores sometimes still fell outside the top 500.
So, this mitigation does not necessarily require removing all citations of a 
certain type (references to works by coauthors, references a reviewer has made 
in the past, etc.) to work against citation-overlap and citation cascade 
methods of ranking.

This method has three main drawbacks. First, it does not consider which 
citations cannot be removed or which citations would have the least 
impact on the message of the review if they are removed. 
Second, this method was not evaluated against embedding methods or 
direct query.
Last, this method will provide no benefit for reviews that do not 
already contain citations. 
The last two drawbacks are addressed in our second mitigation:
review editing.
Nonetheless, the removal of all or some citations is a fairly actionable
and simple mitigation, both on an individual reviewer level and a community 
level. Reviewers can be advised to avoid references to specific papers when 
possible, and conferences can implement tools that inform reviewers 
which referenced works are most closely associated with them and put 
them at highest risk of deanonymization.

\subsection{Review Editing}
\label{sec:mitigations:editing}

We also considered editing reviews with an LLM.
Specifically, we wanted to analyze whether an LLM paraphrasing a review 
and/or removing any references to specific papers reduced the 
accuracy of our attack. 
We used GPT-6 Luna~\cite{OpenAI:Luna} to edit the reviews in the following ways:
\begin{enumerate}
    \item \textbf{paraphrase only:} providing the review with the instructions
    ``Paraphrase this text.''
    \item \textbf{paraphrase + remove:} for reviews that had citations, 
    we provided the review and instructions 
    ``Paraphrase this text and remove any references to specific papers.''
    \item \textbf{remove only:}  for reviews that had citations, 
    we provided the review and instructions 
    ``Remove any references to specific papers in this text.''
\end{enumerate}
We then found the SPECTER2 embedding of each new review version,
ranked them with our embedding-based methods, 
and then performed direct query.
This method can be applied to reviews without citations and can defend 
against embedding methods and direct query. 

\begin{table}[h]
    \centering
    \caption{
        The impact of paraphrasing alone.
    }
    \label{tab:mitigatons:paraphrases_alone}
    \begin{tabular}{@{}r@{\hspace{1em}}r@{\hspace{1em}}r@{\hspace{1em}}r@{\hspace{0.5em}}r@{}}
    \toprule
         &  &  & \multicolumn{2}{c}{paraphrased?} \\
        reviews & ranking & abstract & no & yes  \\
    \midrule
        \multirow{4}{*}{all} & \multirow{2}{*}{first} & required & 19.76 & 8.47 \\
         &  & optional & 17.34 & 6.45 \\
        \cmidrule{2-5} 
         &  \multirow{2}{*}{top-5} & required & 23.79 & 11.29 \\
         &  & optional & 23.39 & 10.08 \\
    \midrule
        \multirow{4}{*}{no citations} & \multirow{2}{*}{first} & required & 14.74 & 4.49 \\
         &  & optional & 13.46 & 1.92 \\
        \cmidrule{2-5} 
         &  \multirow{2}{*}{top-5} & required & 19.87 & 8.33 \\
         &  & optional & 16.67 & 7.69 \\
    \bottomrule
    \end{tabular}
\end{table}

\begin{table}[h]
    \centering
    \caption{
        The impact of paraphrasing and citation removal on reviews with citations.
    }
    \label{tab:mitigatons:paraphrases_removals}
    \begin{tabular}{@{}r@{\hspace{1em}}r@{\hspace{1em}}r@{\hspace{1em}}r@{\hspace{0.5em}}r@{}}
    \toprule
         &  &  & \multicolumn{2}{c}{paraphrased?} \\
        ranking & abstract & citations removed? & no & yes \\
    \midrule
        \multirow{4}{*}{first} & \multirow{2}{*}{required} & no & 28.26 & 15.22 \\
         & & yes & 5.43 & 3.26 \\
        \cmidrule{2-5} 
        & \multirow{2}{*}{optional} & no & 23.91 & 14.13 \\
         & & yes & 6.52 & 4.35 \\
    \midrule
        \multirow{4}{*}{top-5} & \multirow{2}{*}{required} & no & 30.43 & 16.30 \\
         & & yes & 13.04 & 7.61 \\
        \cmidrule{2-5} 
        & \multirow{2}{*}{optional} & no & 34.78 & 14.13 \\
         & & yes & 10.87 & 6.52 \\
    \bottomrule
    \end{tabular}
\end{table}

We saw some difference in the ranking of the new reviews,
with the mean and median rank usually increasing slightly.
After paraphrasing alone, 47 reviews without citations were ranked in the 
top 500 for abstract optional embedding and 49 for abstract required.
Before paraphrasing, the numbers were 51 and 54, respectively.
For reviews with citations, originally 46 were in the top 500
for abstracts optional and 40 for abstracts required.
After paraphrasing, this dropped to 40 and 38 and, after removing citations,
this dropped to 38 and 36. Doing both resulted in 38 and 39 
remaining in the top 500.

Most of the reduction in accuracy was due to direct query,
rather than changes in ranking.
We report the original accuracy and accuracy after paraphrasing alone
in \cref{tab:mitigatons:paraphrases_alone}.
Overall, accuracy was reduced by at least half due to paraphrasing alone
for reviews overall and reviews without citations.
Paraphrasing was particularly effective on reviews without any citations.
We report the combined effects of paraphrasing and citation 
removal in \cref{tab:mitigatons:paraphrases_removals}.
Paraphrasing alone resulted in a drop of at least 9 percentage points 
for reviews with citations, 
but attack accuracy was still higher than for reviews without 
citations or reviews overall.
Removing citations always had a larger effect, with the removal of citations
alone reducing accuracy by at least half. 
Combining both paraphrasing and citation removal had the largest effect,
reducing accuracy from 23--35\% to 3--8\%.

Overall, we found that paraphrasing with an LLM is an effective mitigation
but, when present, removing any references to specific papers has 
a larger effect on attack accuracy. 

This method also has its limitations: it does not consider 
which references change the meaning of the review most if removed.
We also cannot evaluate how much of the reviewer's intention is preserved
when the review is paraphrased.
It is possible that reviewers could edit their reviews---removing all 
or some citations and/or paraphrasing---manually in 
a way that that is most effective at reducing their risk of deanonymization
and conveys the same message as the original review, 
but an evaluation of manual rewrites was out of scope for this work.

\subsection{Institutional-level Mitigations}
\label{sec:mitigations:institutional}

The largest bottleneck affecting our accuracy was the ability 
to narrow down the full set of candidate reviewers to a more 
manageable subset that direct query could be performed on.
We achieved 44--68\% accuracy on all reviews where the true reviewer 
was pre-ranked in the top 500, 
but, at best, we were able to get the true reviewer to be 
ranked in the top 500---and therefore perform direct 
query---for only 41\% of reviews.
We therefore recommend that institutions avoid publishing 
lists of reviewers for individual years or lists shortened or sorted by other 
criteria, especially before final paper decisions are made. 
This will not prevent this attack, but it may make it less effective.
We also recommend that individual reviewers be given the option to opt out 
of being listed in any published lists of reviewers.
The success of this mitigation will differ based on the context.
In some cases, the list of
candidate reviewers may still be easy to approximate and short, especially 
in narrow and specialized areas of knowledge.
For example, NeurIPS published all reviewers by year and paper 
type~\cite{Neurips:Reviewers}.
Even separated by year, this resulted in over 10,000 reviewers.
However, for specialized paper types (evaluations and datasets papers and 
position papers), only a few hundred reviewers were listed. 
If published before final decisions are released, this could make this attack
very achievable for those paper types. 
For smaller conferences such as SACMAT, the risk of deanonymization is even 
higher. In 2025, SACMAT listed only 58 total members of the program committee 
and additional reviewers~\cite{SACMAT:2025:Proceedings}, 
making deanonymization extremely effective 
if this list were released before 
final paper decisions.

An additional mitigation is
to provide authors with only a meta-review compiled by one or multiple 
reviewers that combines feedback from all reviewers, 
rather than individual reviews.
The usage of meta-reviews is already common in computer science, 
though they are released in addition to individual reviews, summarizing 
the case for or against accepting a paper, rather 
than as a replacement for them~\cite{SIGCSE:Meta,ICML:Meta,FAccT:Meta}. 
A meta-review that \emph{replaces} individual reviews would need to be more 
detailed, containing and combining points from all individual reviews.
However, providing only a meta-review might mean some information 
from individual reviews is lost, and preventing this would require 
additional time and labor by reviewers.
An alternative would be to allow a reviewer to mark parts of her review she
does not want shown to authors directly but wants to be included in 
a standard meta-review. Multiple venues have allowed
reviewers to provide feedback that will not be shared directly with 
authors~\cite{CHI:Reviewing,IEEE:ICME}, so an implementation of this 
mitigation could be adding a field that similarly is not shown 
directly to authors and instead is used in the meta-review.
This could be particularly effective if used by reviewers to provide references
to specific papers: references from all reviewers would be combined, 
making it more difficult to identify any individual reviewer.

Ultimately, we do not believe this attack can be fully prevented, so another 
necessary step is to mitigate harm that would come to reviewers if 
their identities are revealed. 
After the 2025 OpenReview leak, the individual responsible was banned 
from submitting to OpenReview and ICLR, papers by any authors who contacted 
reviewers were desk-rejected, and ICLR encouraged witnesses to 
contact them~\cite{ICLR:2025:Response}.
ICML similarly states that any attempts to learn reviewer identities 
can result in the desk rejection of all papers by that 
author~\cite{ICML:PeerReviewEthics}.
ACM explicitly forbids attempts to 
``...identify or contact reviewers...''~\cite{ACM:Peer} and penalties 
may include a ban from publishing in ACM venues~\cite{ACM:Penalties}.
We recommend that venues \emph{explicitly state} and 
\emph{differentiate} the penalties
for attempting to identify reviewers, contacting reviewers, 
and harassing or coercing reviewers, as well 
as provide reasonable and actionable steps for reviewers if they experience 
any of the above, including clear reporting guidelines and 
the option to abnegate from their role as a reviewer.

%% file: discussion.tex
\section{Discussion}
\label{sec:discussion}
In this section, we begin by discussing the role that style played in 
this attack in comparison to semantic content (\cref{sec:discussion:style}).
Next, we go over the limitations of our work in 
\cref{sec:discussion:limitations}.
We follow this with some alternative applications of this attack 
in \cref{sec:discussion:implications} and a discussion 
of ethical considerations in \cref{sec:discussion:ethics}.

\subsection{It's Not (Just) About Style}
\label{sec:discussion:style}
We emphasize that the deanonymization of reviewers does 
not come down to stylometry. 
Our methods use citations, which are unaffected by style,
semantic embeddings, which are not meant to embed stylistic information,
and LLM direct queries.
Only the last of these can meaningfully use the style of the review.
When citations are present, citation-based ranking is as effective as,
if not more effective than, embedding-based ranking:
41\% of reviews with citations 
are ranked in the top 500 with citation cascade, compared to 
39\% of reviews with embedding-based ranking. The advantage is even 
greater for citation-based rankings for the top 100 or fewer.
Regardless of the method used, reviews with citations are more likely to be 
deanonymized.

Style might play some role, particularly when it comes to the use of LLMs
in deanonymization: paraphrasing citation-less reviews 
does not have much impact on how often they are ranked in the top 500 
but it 
does decrease the probability of the reviewer being identified with 
direct query. Nonetheless, it is the semantic content of reviews in general
and any citations in particular that allow for this attack.
Style alone is insufficient for ranking reviews to find a list of likely 
candidates, as we see in our experiments with stylistic embedding models.
Paraphrasing is less effective than citation removal 
in protecting reviews that contain citations from 
deanonymization with direct query.

The fact that this problem does not come down chiefly to the style of writing 
means that it is more difficult to solve. 
While a review rewritten in a different style can still 
convey the same message, the semantic content cannot be changed 
without impacting the information conveyed. We see some success in 
mitigating this attack by removing citations. 
This solution is in line with IEEE's recommendation to omit references 
to specific articles.
However, the removal of citations may not always be possible:
IEEE also states: ``We of course realize that sometimes authors may miss crucial 
references to seminal work, or even very recent publications that the authors 
would benefit from seeing, so if you are going to recommend specific references 
while completing the review, please be sure to explain why you believe they are 
relevant to the work''~\cite{IEEE:BestPractices}.
Our mitigations do not account for references that cannot be removed without
decreasing the utility of the review, such as seminal work, recent publications,
or even references to works cited in the paper being reviewed.

\subsection{Experimental Limitations}
\label{sec:discussion:limitations}
Our evaluation of review deanonymization was limited to a set of 
248 reviews, all from ARR. We were not able to evaluate our methods 
on a larger set of reviews with known reviewers or on reviews
focused on other subfields of computer science or other areas of study 
altogether. While we expect that these methods would also 
be effective when applied to other areas, we are only able to present 
results that pertain to reviews in the area of NLP written in 2022.

Additionally, our work uses API models as part of our attack. 
This means the reproducibility of our experiments is limited.
While we experimented with open-source models in the process of developing
this attack, which would reduce the cost 
of this attack and allow it to be reproduced more accurately,
we found that API models yielded significantly better results.

\subsection{Alternative Applications of this Attack}
\label{sec:discussion:implications}
The methods for deanonymization we describe and our findings about 
the advantage that citations provide have implications for various 
other cases where anonymous or pseudonymous text can contain 
references to specific articles. 
Most obviously, these methods can apply not only to the deanonymization of paper 
authors, but also to anonymous post-publication comments, which can be posted 
on PubPeer~\cite{PubPeer:About}, or non-review anonymous comments, 
which can be enabled on OpenReview~\cite{ICLR:2017:Comment}.
Grant reviews may also be susceptible to these attacks.

In many cases, pseudonymous accounts can make references that could 
jeopardize their anonymity. These methods could apply to pseudonymous
editors of Wikipedia, authors of pseudonymous blogs, or, in specific cases,
pseudonymous users of online forums like Reddit. 

Whistleblower reports or anonymous complaints may contain references 
to specific articles or studies. The U.S. Department of Labor says
relevant studies may be provided in anonymous comments on 
proposed rules~\cite{DOL:Anonymous}.
Whistleblowers may refer to both previously unreleased and 
publicly available sources: the whistleblower in Trump's 2019 
Ukraine scandal referenced publicly available interviews 
and reports~\cite{NYT:TrumpUkraine}.
Similarly, anonymously published articles may contain references that 
allow for deanonymization: 
``I Am Part of the Resistance Inside the Trump Administration'' was published
anonymously in the New York Times~\cite{Anonymous:NYT}, 
though the author is now known~\cite{Shear:2020:Anonymous},
and cites various other articles.

\subsection{Ethical Considerations}
\label{sec:discussion:ethics}

In this work, we describe and evaluate an attack that reveals the identity 
of reviewers in double-blind peer review. 
We specifically focus our evaluation on ARR reviews and reviewers, but 
this method could apply to other subfields of computer science 
or peer reviews outside of computer science. 
If used in practice, this attack would reveal reviewer identities, 
resulting in consequences for reviewers 
similar to those of the 2025 OpenReview ICLR 
leak. In this incident, the identities of authors, reviewers, and 
area chairs that were meant to remain anonymous were revealed,
resulting in harassment and intimidation~\cite{ICLR:2025:Response}. 
As a result, reviewers felt 
pressured to change their scores~\cite{ICLR:2026:Retrospective}.
These negative effects might disproportionately harm some populations:
men were found to be more likely to sign their reviews than 
women~\cite{Fox:2021:Identifying}, which could indicate that women may be 
at greater risk if their identities as reviewers are revealed.
Finally, the ability of authors to learn reviewer identities 
can provide an opportunity for collusion---in the same ICLR incident, 
reviewers were offered bribes~\cite{ICLR:2025:Response}---which puts 
the institution of peer review at risk.

For our work, we use reviews from NLPeer~\cite{Dycke:2023:NLPeer}, 
with data collected by Dycke, et al.~\cite{Dycke:2022:Yes}.
All of our work was done on reviews where the reviewer voluntarily 
agreed to have the review attributed by name: we did not attempt to 
deanonymize or perform author profiling for any reviewer who did not agree to 
have their name released with their review. Because 
NLPeer is a dataset that requires permission to access, 
we do not release our dataset and results directly.

We understand and acknowledge the risks of publishing this attack, but 
we believe they are outweighed by the benefits. 
Acknowledging and evaluating this risk is crucial to preventing 
reviewer deanonymization, building robust systems of support 
for reviewers in the event their identities are revealed, and providing 
actionable advice to reviewers to prevent their identities from 
being revealed.
Anecdotally, we are aware of cases where an author has used an LLM to 
try to reveal the identity of a reviewer.
Even this version of the attack can be effective if the list of candidates is
known and small, and our work extends this basic mode of attack 
to work 
with citation- and embedding-based rankings to cases
where the pool of candidates is large.
We reiterate that this attack is likely 
already a present threat. 

We discuss some mitigations in \cref{sec:mitigations}.
Most of our mitigations come down to changing the text of the review 
in some way in order to reduce the probability that the attack is successful.
They all share the drawback that doing so can change the utility or meaning 
conveyed by the review. 
The most actionable of these methods, we believe, 
is reducing references to specific papers in reviews
and especially avoiding self-citations,
a recommendation which is in line with guidance from 
IEEE~\cite{IEEE:BestPractices}.
We also discuss some mitigations that could be adopted by 
institutions in order to reduce the effectiveness of the attack 
or protect reviewers in \cref{sec:mitigations:institutional}.

Organizations in computer science are aware of the risk of 
reviewer deanonymization~\cite{ICML:PeerReviewEthics}.
Our attack does not exploit any specific vulnerabilities:
rather, it combines and builds on existing methods in 
authorship attribution work. 
This attack does not apply to any organization in particular and can be 
applied in various cases within and outside of the field of computer science.
Hence, we do not report this method to any specific authority.

%% file: conclusion.tex
\section{Conclusion}
\label{sec:conclusion}
In this paper, we describe and evaluate methods, which utilize 
citations in the review, semantic embeddings, and LLM queries,
to deanonymize reviews.
We achieve 19.76\% accuracy and are able to rank the true reviewer 
in the top five 24.19\% of the time. Our methods are even more effective 
on reviews that contain citations---even when we exclude reviews where 
reviewers cite themselves---and on reviews written by area chairs.
We find that, if a reviewer is in a list of 500 or fewer candidates, 
an LLM is able to correctly identify the author of a review 
up to 68\% of the time.
We evaluate some mitigations and find that the removal of citations 
is highly effective at reducing attack accuracy and that
paraphrasing with an LLM can have some success, especially when citations 
are not present in the original review.
We discuss institutional mitigations, other potential applications 
of this attack, and ethical implications.
Our findings show that the risk of authorship attribution of anonymous 
peer reviews is real and significant.
These findings have implications for the way
venues should approach both the prevention of reviewer deanonymization 
and the protection of reviewers whose identities are revealed.